\documentclass{article}

\usepackage{arxiv}

\usepackage[utf8]{inputenc} 
\usepackage[T1]{fontenc}    
\usepackage{hyperref}       
\usepackage{url}            
\usepackage{booktabs}       
\usepackage{amsfonts}       
\usepackage{nicefrac}       
\usepackage{microtype}      
\usepackage{amsmath,amssymb}
\usepackage{cleveref}       
\usepackage{graphicx}
\usepackage{natbib}
\usepackage{doi}
\usepackage{algorithmicx}
\usepackage{algpseudocode}

\newcommand{\sig}[1]{\rlap{$^{#1}$}}
\title{WPPG: Viterbi decoding makes visibility-graph pulse detection in the photoplethysmogram precise}

\author{ \href{https://orcid.org/0000-0003-1834-076X}{\includegraphics[scale=0.06]{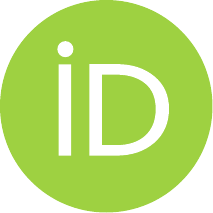}\hspace{1mm}Seungwoo~Han} \\
	Department of Electrical Engineering and Computer Science\\
	Tokyo University of Agriculture and Technology\\
	Tokyo 184-8588, Japan \\
	\texttt{han@sip.tuat.ac.jp} \\
}

\renewcommand{\shorttitle}{Visibility-graph Viterbi PPG beat detection}

\hypersetup{
pdftitle={WPPG: Viterbi decoding makes visibility-graph pulse detection in the photoplethysmogram precise},
pdfsubject={eess.SP},
pdfauthor={Seungwoo Han},
pdfkeywords={Photoplethysmography, Beat detection, Visibility graph, Viterbi algorithm, Wearable sensing},
}

\begin{document}
\maketitle

\begin{abstract}
\textbf{Purpose:} Detecting individual pulses in the photoplethysmogram enables continuous monitoring of heart rate and its variability on wearable and bedside devices, but diastolic peaks and changing pulse amplitudes make detection error-prone. This study develops a detector, WPPG, that rarely produces false detections.

\textbf{Methods:} WPPG scores candidate peaks by the node weights of a weighted horizontal visibility graph and selects the beat sequence with a Viterbi decoder that penalises intervals far from the local pulse period. Following a published protocol with electrocardiogram-derived reference beats, WPPG is compared with four open-source detectors on 288 intensive care recordings and evaluated on 42 manually annotated recordings and, by agreement, on 71 wearable recordings.

\textbf{Results:} WPPG makes the fewest false detections on every intensive care dataset, 15--65\% fewer than the multi-scale peak and trough detector MSPTDfast v2, which shared the highest accuracy in a recent benchmark, and 21--53\% fewer than the visibility-graph R-peak detector FastWHVG. On the annotated recordings, it makes none outside artefacts and places its peaks with the smallest timing error. Replacing the decoder by a threshold introduces false detections on the annotated recordings, whereas replacing the node weights by the normalised amplitude changes the accuracy little, so that the precision stems from the decoder rather than from the graph. WPPG misses more beats than MSPTDfast, most clearly in neonates and in atrial fibrillation, and the wearable recordings are analysed only at rest.

\textbf{Conclusion:} Viterbi decoding thus makes visibility-graph pulse detection precise.
\end{abstract}


\section{Introduction}\label{sec:introduction}

The photoplethysmogram (PPG) optically measures blood volume changes in the microvasculature and is recorded by pulse oximeters in hospitals as well as by most smartwatches and fitness trackers \citep{tamura2019bmel,charlton2022procieee,charlton2023roadmap,park2022review,kim2023wearable,lapsa2024review}. Many applications of the PPG start from the times of individual pulses, including heart rate and pulse rate variability \citep{mejia2022chapter,jan2019prv}, screening for atrial fibrillation (AF) \citep{ding2024af}, and cuffless blood pressure estimation \citep{park2023pat}. Beat detection is therefore the first step of many analyses, and each false detection splits an inter-beat interval in two.

However, several properties of the PPG complicate pulse detection: its morphology varies across individuals, measurement sites and devices; the diastolic wave can form a second peak within each pulse; and its amplitude drifts with perfusion \citep{park2022review,charlton2022benchmark}.

Many detectors have been proposed, based on the waveform envelope \citep{han2022wepd}, multi-scale peak and trough detection (MSPTD) \citep{bishop2018msptd}, dynamic time warping \citep{martinez2022springdtw}, attractor reconstruction \citep{pettit2024spar}, slope-sum dilation \citep{desai2026morphssf}, automatic multiscale-based peak detection \citep{scholkmann2012ampd,tuyen2022} or convolutional neural networks \citep{kazemi2022}. In a recent benchmark against reference beats derived from the electrocardiogram (ECG), MSPTD and its successor, MSPTDfast v2, shared the highest accuracy \citep{charlton2025msptdfast}.

Visibility graphs (VGs) map a time series to a network of mutually visible samples \citep{lacasa2008vg}; in the horizontal visibility graph (HVG), two samples are linked if both are higher than every sample between them \citep{luque2009hvg}. \citet{koka2022vg} showed that, in a directed VG of the ECG, R-peaks are the nodes from which many long downward paths start, so a $k$-hop centrality emphasises them; a threshold applied to the ECG weighted by these centralities then yields sample-accurate R-peaks. \citet{emrich2023vg} accelerated this detector with a weighted HVG, called FastWHVG. Systolic peaks likewise dominate their neighbourhood in the PPG, so these centralities could also serve as evidence for PPG pulses.

For the PPG, however, a fixed threshold is a fragile decision rule: it can miss small pulses or accept diastolic peaks. The two cases differ in timing: a diastolic peak follows the systolic peak within the same pulse, whereas a small pulse follows the preceding beat after roughly the current pulse period. Exploiting this interval calls for selecting the beats jointly as a sequence rather than one at a time.

The Viterbi algorithm, a form of dynamic programming (DP), selects the state sequence that jointly maximises local evidence and transition scores \citep{forney1973}. \citet{ellis2007beat} used DP to track beats in music. Hidden Markov models (HMMs) have been used to detect heartbeats in ECG and arterial pressure signals \citep{pimentel2015hsmm,altuve2021hmm} and to infer beat sequences from the PPG \citep{gao2018edhmm}. \citet{aygun2020ibi} selected PPG beats as a shortest path through candidate fiducial points, with edge costs that penalise intervals far from the average inter-beat interval.

Inspired by VG R-peak detection, we propose WPPG, which decodes the node weights of a weighted HVG of the PPG with the Viterbi algorithm: the node weights serve as the evidence that each candidate is a beat, and a Viterbi recursion penalises candidates that do not fit the local pulse period. We compare WPPG with four open-source detectors, including FastWHVG applied unchanged, against ECG-derived reference beats and manual peak annotations, and measure agreement among the detectors on wearable recordings. We then replace the node weights and the decoder in turn by a simpler alternative to identify which of them reduces false detections.

\begin{figure}[!t]
	\centering
	\includegraphics{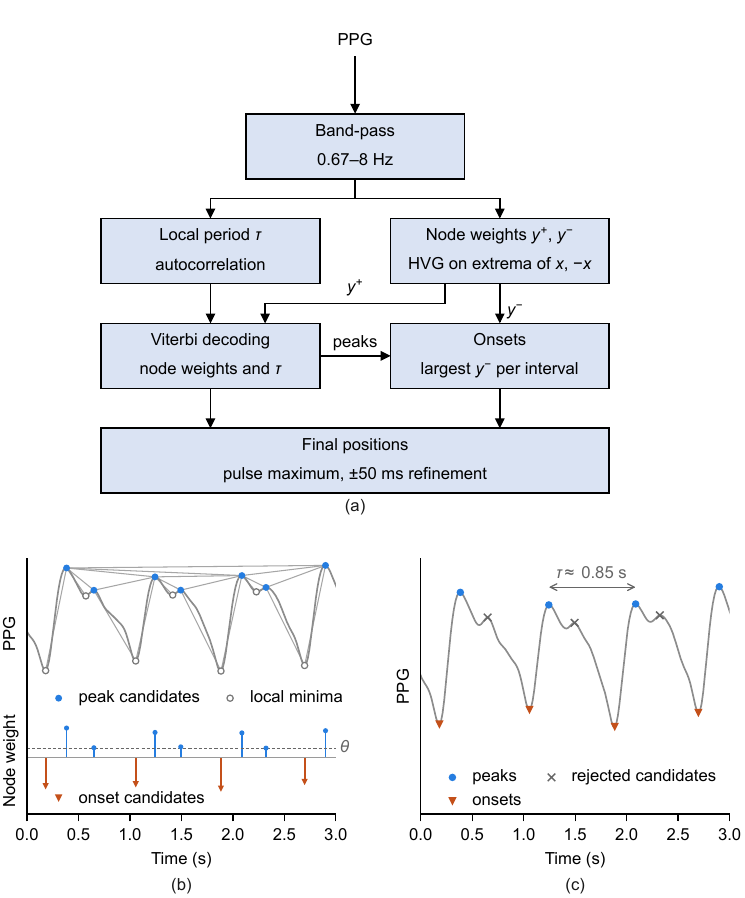}
	\caption{Overview of WPPG on 3\,s of resting wrist PPG from participant S4 of WESAD \citep{schmidt2018wesad}. (a) Processing pipeline. (b) Weighted horizontal visibility graph over the peak candidates and local minima, with the node weights of the peak candidates drawn upwards and those of the onset candidates drawn downwards; the dashed line marks the offset $\theta$ of \eqref{eq:viterbi}. (c) Beat sequence selected by Viterbi decoding. The diastolic peaks have node weights close to $\theta$ in (b) but are rejected in (c), because they follow the preceding systolic peak after only about $0.3\tau$}
	\label{fig:pipeline}
\end{figure}

\section{Materials and methods}

\subsection{WPPG algorithm}\label{subsec:detector}

As illustrated in Figure~\ref{fig:pipeline} and summarised in Figure~\ref{fig:pseudocode}, WPPG computes node weights from an HVG, estimates the local pulse period, decodes the beat sequence with the Viterbi algorithm and then derives the pulse onsets.

\begin{figure}[!t]
	\small
	\begin{algorithmic}[1]
		\Require PPG $x_{\mathrm{raw}}$ sampled at $f_{\mathrm{s}}$
		\Ensure Pulse peaks $\mathcal{K}$ and pulse onsets $\mathcal{O}$
		\State $x \gets$ zero-phase second-order Butterworth band-pass filter of $x_{\mathrm{raw}}$, 0.67--8\,Hz
		\State $\mathbf{y}^{+} \gets \Call{NodeWeights}{x}$, \quad $\mathbf{y}^{-} \gets \Call{NodeWeights}{-x}$
		\State $\tau \gets$ local pulse period of $x$ \Comment{Section~\ref{subsubsec:period}}
		\State $\mathcal{K} \gets \Call{Decode}{\mathbf{y}^{+}, \tau}$
		\State move each peak in $\mathcal{K}$ to the maximum of $x$ within $\pm$50\,ms
		\For{each interval between consecutive peaks, and before the first peak}
		\State add to $\mathcal{O}$ the node with the largest $y^{-}$, or else the minimum of $x$
		\EndFor
		\State move each peak to the maximum of $x$ between its neighbouring onsets
		\State move peaks and onsets to the extremum within $\pm$50\,ms of $x_{\mathrm{raw}}$ band-passed at 0.5--10\,Hz
		\State \Return $\mathcal{K}, \mathcal{O}$
		\Statex
		\Function{NodeWeights}{$s$}
		\State $V \gets$ local maxima of $s$ above its median and all local minima of $s$
		\State build the directed weighted HVG on $V$, $M \gets |V|$ \Comment{\eqref{eq:hvg}, \eqref{eq:weight}}
		\State $\mathbf{c} \gets \mathbf{1}/M$
		\Repeat
		\State $\mathbf{c} \gets \mathbf{W}\mathbf{c} / \|\mathbf{W}\mathbf{c}\|_2$ \Comment{\eqref{eq:khop}}
		\Until{$\|\mathbf{c}\|_0 \le \beta M$}
		\State set $\mathbf{c}$ to zero at the local minima and divide it by its centred 4-s moving maximum
		\State \Return $\mathbf{c}$
		\EndFunction
		\Statex
		\Function{Decode}{$\mathbf{y}, \tau$}
		\For{$j = 1, \dots, J$} \Comment{local maxima with $y_j > 0$, in time order}
		\State compute $A_j$, $B_j$ and $\delta_j$ by \eqref{eq:viterbi}--\eqref{eq:setQ}; keep the best predecessor
		\EndFor
		\State \Return the candidates on the path traced back from $\arg\max_j \delta_j$
		\EndFunction
	\end{algorithmic}
	\vspace{4pt}
	\caption{Pseudocode of WPPG pulse peak and onset detection}
	\label{fig:pseudocode}
\end{figure}

\subsubsection{Pre-processing and graph nodes}\label{subsubsec:nodes}
The PPG, sampled at $f_{\mathrm{s}}$, is band-pass filtered between 0.67 and 8\,Hz with a second-order Butterworth filter applied forwards and backwards, giving the signal $x$. FastWHVG uses only the local maxima above the median as nodes \citep{emrich2023vg}. In the PPG, however, this subset can contain a systolic peak that is lower than every subset node it can see; such a node has no outgoing edge and a centrality of zero, so that its pulse is lost. We therefore use as nodes the local maxima above the median of the filtered signal together with all local minima, so that every candidate peak has a lower node to point to.

\subsubsection{Weighted HVG and node weights}\label{subsubsec:graph}
Following \citet{emrich2023vg}, nodes $(t_a,x_a)$ and $(t_b,x_b)$ with $t_a<t_b$ are connected if all nodes between them are lower than both,
\begin{equation}
x_l < \min(x_a, x_b) \quad \text{for all } l \text{ with } t_a < t_l < t_b; \label{eq:hvg}
\end{equation}
the edge is directed from the higher to the lower node and weighted by the absolute slope
\begin{equation}
w_{ab} = \frac{|x_a - x_b|}{t_b - t_a}. \label{eq:weight}
\end{equation}
With $\mathbf{W}$ the weighted adjacency matrix of the $M$ nodes, the $k$-hop centrality sums the weights of the paths of length $k$ that leave each node \citep{koka2022vg}. It is computed iteratively for the vector $\mathbf{c}$ of node centralities, with $m$ the iteration index, as
\begin{equation}
\mathbf{c}^{(m+1)} = \frac{\mathbf{W}\,\mathbf{c}^{(m)}}{\lVert \mathbf{W}\,\mathbf{c}^{(m)} \rVert_2}, \qquad \mathbf{c}^{(0)} = \tfrac{1}{M}\mathbf{1}, \label{eq:khop}
\end{equation}
until the number of non-zero entries has fallen to $\beta M$, with $\beta=0.85$ \citep{emrich2023vg}. Systolic peaks see more lower nodes, and over steeper slopes, than diastolic peaks, notches and noise maxima, and therefore receive higher centralities, as shown in Figure~\ref{fig:pipeline}(b). The centralities of the local minima are set to zero, and the remaining values are divided by their centred moving maximum over 4\,s, so that the node weights $y_j\in[0,1]$ are insensitive to slow changes in pulse amplitude.

\subsubsection{Local pulse period}\label{subsubsec:period}
The local pulse period $\tau$ is estimated from the autocorrelation of the filtered signal, normalised by the window length, in 8-s windows with a 2-s hop, over lags corresponding to 30--220 beats per minute. The largest local maximum of the autocorrelation in this range can lie at twice the true period when motion or respiration modulates the signal, and the decoder then skips every other beat. To prevent such period doubling, we take the shortest lag with a local maximum of at least $\rho=0.6$ times the largest one, refine it by parabolic interpolation, and interpolate $\tau$ linearly to the time of each candidate.

\subsubsection{Viterbi decoding of node weights}\label{subsubsec:viterbi}
Let the candidates $j=1,\dots,J$ be the local maxima with $y_j>0$, ordered by their times $t_j$. The best score of a beat sequence that ends at candidate $j$ is
\begin{align}
\delta_j &= (y_j-\theta) + \max\{A_j,\; B_j,\; 0\}, \label{eq:viterbi}\\
A_j &= \max_{i\in\mathcal{P}_j} \bigl[\delta_i - \alpha \ln^{2}(\Delta_{ij}/\tau_j)\bigr], \label{eq:continue}\\
B_j &= \max_{i\in\mathcal{Q}_j} \delta_i - R, \label{eq:restart}
\end{align}
where $\Delta_{ij}=t_j-t_i$, the zero starts a new sequence at candidate $j$, the maximum over an empty set is $-\infty$, and
\begin{align}
\mathcal{P}_j &= \{\, i : t_j-\gamma\tau_j \le t_i \le t_j-\Delta_{\min} \,\}, \label{eq:setP}\\
\mathcal{Q}_j &= \{\, i : t_i \le t_j-\max(\Delta_{\min},\,\kappa\tau_j) \,\}. \label{eq:setQ}
\end{align}
The continuation term $A_j$ appends candidate $j$ to a sequence that ends between $\Delta_{\min}$ and $\gamma\tau_j$ earlier, with a penalty that grows with the squared logarithm of the ratio between the interval and the local period, as in DP beat tracking \citep{ellis2007beat}. The restart term $B_j$ resumes a sequence after a gap at a fixed cost $R$, which lets the decoder recover from missed beats and artefacts. It is allowed only after a gap of at least $\kappa\tau_j$, so a diastolic peak immediately following a systolic peak cannot enter through a restart. Together, the two terms form the transition scores of the decoder. The detected peaks are the candidates on the path traced back from the candidate with the largest $\delta_j$, as in Figure~\ref{fig:pipeline}(c). We use $\theta=0.3$, $\alpha=1$, $R=0.5$, $\Delta_{\min}=0.25$\,s, $\gamma=2.5$ and $\kappa=0.5$.

\subsubsection{Pulse onsets and final positions}\label{subsubsec:onsets}
Pulse onsets are detected with the same node weights computed on $-x$: between each pair of consecutive peaks and before the first peak, the onset is the candidate with the largest weight or, if there is none, the minimum of $x$. Because the slope-weighted graph favours the steepest wave of a pulse, which need not be its highest, each peak is then moved to the highest point of its pulse between the neighbouring onsets. Finally, peaks and onsets are moved to the extremum within $\pm$50\,ms of a 0.5--10\,Hz band-passed copy of the raw signal, because the lower cut-off frequency of 0.67\,Hz slightly shifts the troughs.

Apart from $\beta$, the parameters were chosen empirically. The correction of period doubling, the minimum gap of $\kappa\tau_j$ before a restart and the move to the pulse maximum were introduced after inspecting the resting wrist recordings of WESAD \citep{schmidt2018wesad} and PPG-DaLiA \citep{reiss2019dalia}, which are therefore development data. No parameter was tuned on the benchmark, manually annotated or W3-PPG datasets.

\subsection{Compared algorithms and datasets}\label{subsec:datasets}

We compare WPPG with four open-source detectors: MSPTDfast v2 \citep{charlton2025msptdfast}, MSPTDfast v1 \citep{charlton2024cinc}, waveform envelope peak detection (WEPD) \citep{han2022wepd} and FastWHVG \citep{emrich2023vg}, which is applied unchanged, including its 4-Hz high-pass filter, to test its transfer from the ECG.

Table~\ref{tab:datasets} summarises the datasets. BIDMC \citep{pimentel2017bidmc,goldberger2000physionet} and the MIMIC PERform Testing and AF datasets \citep{charlton2022benchmark,johnson2016mimic} contain PPG and ECG from intensive care patients: adults in BIDMC, 100 adults and 100 neonates in the Testing dataset, and 19 adults with and 16 without AF in the AF dataset \citep{bashar2019noise,bashar2020afannot}. CapnoBase \citep{karlen2013capnobase} contains fingertip PPG with manually annotated pulse peaks and, in 19 records, annotated artefact periods. WESAD \citep{schmidt2018wesad} and PPG-DaLiA \citep{reiss2019dalia} provide wrist PPG from healthy adults, from which we use the 120\,s at the centre of the longest baseline period of WESAD and of the longest sitting period of PPG-DaLiA. From W3-PPG \citep{w3ppg}, we use the green-light PPG channel of the Shimmer earlobe clip and take the 10\,s at the centre of the longest seated-rest period of each participant, after excluding seven participants without activity labels or with a constant signal.

\begin{table}[t]
	\caption{Demographic and recording characteristics of the datasets}
	\label{tab:datasets}
	\centering
	\begin{tabular*}{\textwidth}{@{\extracolsep{\fill}}lrrrclr}
		\toprule
		Dataset & $n$ & Male & Female & Age (years) & Data used per record & $f_{\mathrm{s}}$ (Hz) \\
		\midrule
		BIDMC \citep{pimentel2017bidmc} & 53 & 20$^{a}$ & 32$^{a}$ & $63.2 \pm 17.1^{a}$ & Whole, 8\,min & 125 \\
		\multicolumn{7}{@{}l}{MIMIC PERform \citep{charlton2022benchmark}} \\
		\quad Testing & 200 & -- & -- & -- & Whole, 10\,min & 125 \\
		\quad AF & 35 & -- & -- & -- & Whole, 20\,min & 125 \\
		CapnoBase \citep{karlen2013capnobase} & 42 & -- & -- & $20.9 \pm 19.5^{b}$ & Whole, 8\,min & 300 \\
		WESAD \citep{schmidt2018wesad} & 15 & 12 & 3 & $27.5 \pm 2.4$ & Rest, 120\,s & 64 \\
		PPG-DaLiA \citep{reiss2019dalia} & 15 & 7 & 8 & $30.6 \pm 9.6$ & Rest, 120\,s & 64 \\
		W3-PPG \citep{w3ppg} & 41 & 17 & 24 & $39.6 \pm 13.5$ & Rest, 10\,s & 128 \\
		\bottomrule
	\end{tabular*}
	\par\smallskip
	\parbox{\linewidth}{\small $n$, number of records; $f_{\mathrm{s}}$, sampling frequency; --, not reported. Age is expressed as mean $\pm$ standard deviation. Whole, the whole recording; Rest, the segment at the centre of the longest rest period of each recording, as described in Section~\ref{subsec:datasets}.
		$^{a}$Gender not reported for one record; age over 49 records, excluding three recorded as 90+ and one not reported.
		$^{b}$29 paediatric and 13 adult patients; age over 41 records, excluding one not reported.\par}
\end{table}

\subsection{Benchmarking protocol with ECG-derived reference beats}\label{subsec:benchmark}

We follow the protocol of \citet{charlton2025msptdfast}. Each PPG record is filtered with a 0.67--8\,Hz band-pass filter and split into 20-s windows with 5-s overlap, and detections closer than 150\,ms in overlapping windows are counted once. The beat time is defined as the mid-amplitude point of each systolic upslope \citep{peralta2019}. Reference beats are ECG beats on which two ECG beat detectors, jqrs \citep{behar2014jqrs,johnson2014} and R-DECO \citep{moeyersons2019rdeco}, agree within 150\,ms. For each detector, the PPG beats are aligned to the reference beats by the time lag within $\pm$10\,s that maximises the number of matched beats, re-estimated every 300 beats. A reference beat with a PPG beat within 150\,ms is counted as a true positive (TP), whereas unmatched PPG beats are false positives (FP) and unmatched reference beats are false negatives (FN). For each record, sensitivity (Se.), positive predictive value (PPV), also called precision, and F1-score are defined as
\begin{equation}
\mathrm{Se.} = \frac{\mathrm{TP}}{\mathrm{TP}+\mathrm{FN}}, \qquad \mathrm{PPV} = \frac{\mathrm{TP}}{\mathrm{TP}+\mathrm{FP}}, \qquad
\mathrm{F1} = \frac{2\,\mathrm{TP}}{2\,\mathrm{TP}+\mathrm{FP}+\mathrm{FN}}.
\label{eq:metrics}
\end{equation}

\subsection{Evaluation on manual peak annotations}\label{subsec:capno}

Each CapnoBase record is resampled from 300 to 64\,Hz and processed as a whole, and a detected peak within 150\,ms of an annotated peak is counted as correct. Annotations and detections inside annotated artefact periods, extended on both sides by the tolerance, or in the first and last second are excluded. The timing error of a correct detection is its absolute time difference from the annotated peak on the 300-Hz grid of the annotations.

\subsection{Agreement analysis on wearable recordings}\label{subsec:agreement}

WESAD, PPG-DaLiA and W3-PPG provide no beat annotations, so we measure agreement rather than accuracy. We group the detectors into three families, MSPTD, WEPD and WPPG, where a beat counts for the MSPTD family when both MSPTDfast versions find it. A member of a family is scored against the beats that both other families find within 150\,ms; FastWHVG takes no part in the consensus and is scored against the beats found by at least two of the three families. Agreement is expressed as the F1-score of \eqref{eq:metrics} against this reference. The same rule is applied to onsets, which FastWHVG does not return. All signals are analysed at 64\,Hz.

\subsection{Ablation design}\label{subsec:ablation}

We replace the node weights and the decoder each by a simpler alternative in a $2\times2$ design. As evidence for peaks and onsets, we use either the node weight or the normalised amplitude, defined as the height of the candidate above the median of the filtered signal divided by the centred 4-s moving maximum of these heights. For selection, we use either the Viterbi decoder or a threshold: candidates whose evidence exceeds the decoder's $\theta$ are accepted in order of decreasing evidence, and a candidate closer than $\Delta_{\min}$ to an accepted one is rejected. All other steps and parameter values are those of WPPG. The variants are evaluated as in Sections~\ref{subsec:benchmark} and~\ref{subsec:capno} and, against the consensus reference of WPPG, on W3-PPG, which was not used during development.

\subsection{Statistical analysis}\label{subsec:stats}

Per-record F1-scores, sensitivities and PPVs are summarised by their median, and timing errors and agreement values by their mean. WPPG is compared with each comparator, and each ablation variant with WPPG, by the two-sided Wilcoxon signed-rank test. The test is applied to paired per-record F1-scores, to CapnoBase mean absolute timing errors and, in the ablation, to agreements on W3-PPG. The $p$-values are adjusted by the Holm procedure over the comparisons within each dataset or subgroup \citep{holm1979}, and adjusted $p$-values below 0.05 are considered significant.

Claude (Anthropic) assisted, under the author's direction, with the analysis code and with drafting and editing the text; the author checked all of it.

\section{Results}

\subsection{Accuracy against ECG-derived reference beats}\label{subsec:res-benchmark}

\begin{figure}[!t]
	\centering
	\includegraphics{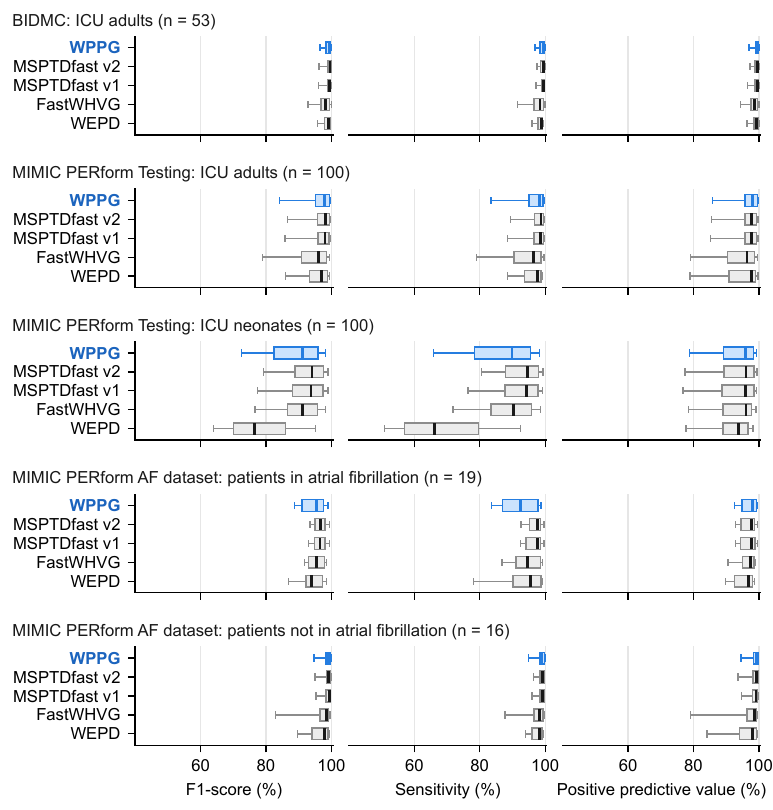}
	\caption{Per-record F1-score, sensitivity and positive predictive value against ECG-derived reference beats. WPPG has a positive predictive value similar to or higher than that of the comparators but a lower sensitivity than MSPTDfast, most clearly in neonates and in atrial fibrillation. Boxes span the interquartile range, whiskers the 10th to 90th percentiles, and the line marks the median. ICU, intensive care unit}
	\label{fig:accuracy}
\end{figure}

Table~\ref{tab:results} and Figure~\ref{fig:accuracy} present the results. The comparators reproduce the published benchmark: on MIMIC PERform Testing, the median F1-scores of MSPTDfast v2 and WEPD equal the published values of 96.8\% and 90.1\%, and that of MSPTDfast v1 is 96.9\% against the published 96.6\% \citep{charlton2025msptdfast}.

On BIDMC and in the patients without AF, WPPG does not differ significantly from either MSPTDfast version. On MIMIC PERform Testing, it is less accurate than MSPTDfast v2, with median F1-scores of 95.5\% and 96.8\%; the difference is 0.1 percentage points in adults and 3.0 points in neonates, where it arises mainly from sensitivity, 89.9\% against 94.6\%, at a similar PPV. In patients with AF, WPPG achieves the highest PPV, 98.0\% against 97.6\% for MSPTDfast v2, but a lower sensitivity, 92.5\% against 97.6\%. WPPG is more accurate than WEPD in every group except AF, and than FastWHVG in every group except AF and the neonates, where FastWHVG is better in 55 of the 100 records.

WPPG makes the fewest false detections on every intensive care dataset, 15--65\% fewer than MSPTDfast v2 and 21--53\% fewer than FastWHVG. Only in the neonates do WEPD and FastWHVG make fewer, WEPD at a median sensitivity of 66.1\% and FastWHVG at 90.4\% against 89.9\% for WPPG. The lower F1-scores of WPPG thus stem from sensitivity: it misses more beats than both MSPTDfast versions in every group.

\begin{table}[!tp]
	\caption{Accuracy against ECG-derived reference beats and manual peak annotations, and agreement on wearable recordings. WPPG makes the fewest false positives in every group except the neonates and none on CapnoBase}
	\label{tab:results}
	\centering
	\begin{tabular*}{\textwidth}{@{\extracolsep{\fill}}lccccc}
		\toprule
		Method & WPPG & MSPTDfast v2 & MSPTDfast v1 & FastWHVG & WEPD \\
		\midrule
		\multicolumn{6}{@{}l}{\textit{F1-score (\%)}} \\
		BIDMC & 99.5 & \textbf{99.6} & 99.4 & 98.3\sig{*} & 99.1\sig{*} \\
		\multicolumn{6}{@{}l}{MIMIC PERform Testing} \\
		\quad All & 95.5 & 96.8\sig{**\dagger} & \textbf{96.9}\sig{**\dagger} & 94.0\sig{*} & 90.1\sig{**} \\
		\quad Adults & 98.0 & \textbf{98.1}\sig{*\dagger} & \textbf{98.1}\sig{*\dagger} & 96.1\sig{**} & 96.8\sig{*} \\
		\quad Neonates & 91.1 & \textbf{94.1}\sig{**\dagger} & 93.8\sig{**\dagger} & 91.1\sig{*\dagger} & 76.5\sig{**} \\
		\multicolumn{6}{@{}l}{MIMIC PERform AF dataset} \\
		\quad AF & 95.5 & \textbf{96.6}\sig{**\dagger} & 96.5\sig{**\dagger} & 95.4 & 94.0 \\
		\quad Non-AF & 99.1 & 99.2 & \textbf{99.3} & 98.4\sig{*} & 98.0\sig{*} \\
		\midrule
		\multicolumn{6}{@{}l}{\textit{False positives}} \\
		BIDMC & \textbf{302} & 853 & 780 & 644 & 678 \\
		\multicolumn{6}{@{}l}{MIMIC PERform Testing} \\
		\quad All & \textbf{6,004} & 7,029 & 6,900 & 7,616 & 6,848 \\
		\quad Adults & \textbf{2,385} & 2,900 & 2,851 & 4,052 & 3,533 \\
		\quad Neonates & 3,619 & 4,129 & 4,049 & 3,564 & \textbf{3,315} \\
		\multicolumn{6}{@{}l}{MIMIC PERform AF dataset} \\
		\quad AF & \textbf{958} & 1,166 & 1,158 & 1,307 & 1,367 \\
		\quad Non-AF & \textbf{318} & 377 & 370 & 1,072 & 916 \\
		\midrule
		\multicolumn{6}{@{}l}{\textit{Manual peak annotations}} \\
		\multicolumn{6}{@{}l}{CapnoBase} \\
		\quad False positives & \textbf{0} & 16 & 8 & 25 & 898 \\
		\quad False negatives & \textbf{3} & 12 & 10 & 28 & 347 \\
		\quad Records with errors & \textbf{2} & 8 & 5 & 15 & 42 \\
		\quad Timing error (ms) & \textbf{7.7} & 8.6\sig{**} & 8.6\sig{**} & 37.4\sig{**} & 8.8\sig{**} \\
		\midrule
		\multicolumn{6}{@{}l}{\textit{Agreement on wearable recordings (\%)}} \\
		\multicolumn{6}{@{}l}{Peaks} \\
		\quad WESAD & 95.9 & 96.0 & 95.6 & 52.0 & 90.4 \\
		\quad PPG-DaLiA & 96.8 & 96.2 & 96.4 & 25.9 & 89.6 \\
		\quad W3-PPG & 98.9 & 99.4 & 99.4 & 68.5 & 86.3 \\
		\multicolumn{6}{@{}l}{Onsets} \\
		\quad WESAD & 95.2 & 97.7 & 97.5 & -- & 94.4 \\
		\quad PPG-DaLiA & 97.6 & 98.3 & 98.4 & -- & 92.6 \\
		\quad W3-PPG & 95.0 & 98.3 & 97.4 & -- & 86.2 \\
		\bottomrule
	\end{tabular*}
	\par\smallskip
	\parbox{\linewidth}{\small F1-scores are medians over records, false positives are totals over records, timing errors are per-record mean absolute timing errors averaged over records and agreements are means over segments; bold marks the best value in each row of the F1-score, false-positive and CapnoBase blocks; $^{*}$ and $^{**}$ mark Holm-adjusted $p<0.05$ and $p<0.001$ in Wilcoxon signed-rank tests against WPPG, and $^{\dagger}$ marks a difference in favour of the comparator; agreements are not tested, because each detector is scored against a different reference; --, not applicable, because FastWHVG returns no onsets.\par}
\end{table}

\subsection{Accuracy against manual peak annotations}\label{subsec:res-capno}

On CapnoBase, WPPG makes no false detections and misses 3 of the 27,706 annotated peaks, the fewest false and missed detections of all detectors. Only 2 of its 42 records contain an error, whereas MSPTDfast v2 and v1 make 28 and 18 errors in 8 and 5 records, FastWHVG makes 53 errors in 15 records and WEPD makes errors in every record. The mean absolute timing error of WPPG, 7.7\,ms, is lower than that of each comparator in 32 to 40 of the 42 records, with a Holm-adjusted $p$ below 0.001 in all four comparisons.

\begin{table}[!t]
	\caption{Ablation study, in which the node weights and the Viterbi decoder of WPPG are each replaced by a simpler alternative in a $2\times2$ design. With the decoder, neither evidence makes a false positive on CapnoBase; with the threshold, the node weights and the amplitude make 25 and 14}
	\label{tab:ablation}
	\centering
	\begin{tabular*}{\textwidth}{@{\extracolsep{\fill}}lcccc}
		\toprule
		Selection & \multicolumn{2}{c}{Viterbi decoder} & \multicolumn{2}{c}{Threshold} \\
		\cmidrule(lr){2-3}\cmidrule(lr){4-5}
		Evidence & Node weights & Amplitude & Node weights & Amplitude \\
		& (WPPG) & & & \\
		\midrule
		\multicolumn{5}{@{}l}{\textit{F1-score (\%)}} \\
		BIDMC & \textbf{99.5} & \textbf{99.5} & 99.3 & 99.4 \\
		\multicolumn{5}{@{}l}{MIMIC PERform Testing} \\
		\quad All & 95.5 & \textbf{95.9} & 94.9 & 94.7\sig{**} \\
		\quad Adults & 98.0 & \textbf{98.1}\sig{*\dagger} & 97.1\sig{**} & 97.5\sig{**} \\
		\quad Neonates & 91.1 & 91.1\sig{*} & \textbf{92.3}\sig{**\dagger} & 90.8 \\
		\multicolumn{5}{@{}l}{MIMIC PERform AF dataset} \\
		\quad AF & 95.5 & 95.2 & \textbf{96.4} & 96.1 \\
		\quad Non-AF & 99.1 & \textbf{99.2} & 98.5\sig{**} & 99.0 \\
		\midrule
		\multicolumn{5}{@{}l}{\textit{False positives}} \\
		BIDMC & 302 & \textbf{283} & 355 & 288 \\
		\multicolumn{5}{@{}l}{MIMIC PERform Testing} \\
		\quad All & 6,004 & \textbf{5,934} & 6,988 & 6,272 \\
		\quad Adults & 2,385 & \textbf{2,245} & 3,348 & 2,701 \\
		\quad Neonates & 3,619 & 3,689 & 3,640 & \textbf{3,571} \\
		\multicolumn{5}{@{}l}{MIMIC PERform AF dataset} \\
		\quad AF & 958 & 929 & 1,044 & \textbf{912} \\
		\quad Non-AF & 318 & \textbf{295} & 812 & 578 \\
		\midrule
		\multicolumn{5}{@{}l}{\textit{Manual peak annotations}} \\
		\multicolumn{5}{@{}l}{CapnoBase} \\
		\quad False positives & \textbf{0} & \textbf{0} & 25 & 14 \\
		\quad False negatives & \textbf{3} & 4 & 10 & 11 \\
		\quad Records with errors & \textbf{2} & 3 & 8 & 4 \\
		\midrule
		\multicolumn{5}{@{}l}{\textit{Agreement on W3-PPG (\%)}} \\
		\quad Peaks & \textbf{98.9} & \textbf{98.9} & 95.9\sig{*} & 96.9\sig{*} \\
		\quad Onsets & 95.0 & \textbf{97.7}\sig{*\dagger} & 92.3\sig{*} & 95.7 \\
		\bottomrule
	\end{tabular*}
	\par\smallskip
	\parbox{\linewidth}{\small F1-scores are medians over records, false positives are totals over records and agreements are means over segments, with every variant scored against the consensus reference of WPPG; bold marks the best value in each row; $^{*}$ and $^{**}$ mark Holm-adjusted $p<0.05$ and $p<0.001$ in Wilcoxon signed-rank tests against WPPG, and $^{\dagger}$ marks a difference in favour of the variant.\par}
\end{table}

\subsection{Agreement on wearable recordings}\label{subsec:res-agreement}

The peaks of WPPG agree with the consensus of the other detector families about as well as those of the MSPTDfast versions, with mean agreements of 95.9\%, 96.8\% and 98.9\% on WESAD, PPG-DaLiA and W3-PPG, whereas those of FastWHVG agree least. For onsets, both MSPTDfast versions agree better than WPPG on all three datasets, most clearly on W3-PPG.

\subsection{Ablation study}\label{subsec:res-ablation}

Table~\ref{tab:ablation} shows that replacing the node weights by the normalised amplitude under the decoder changes the median F1-score by at most 0.4 percentage points. The amplitude is significantly more accurate in the adults and less accurate in the neonates of MIMIC PERform Testing, agrees better for onsets on W3-PPG and makes fewer false detections in five of the six benchmark groups.

In contrast, replacing the decoder by the threshold lowers the F1-score in the adults of MIMIC PERform Testing from 98.0\% to 97.1\% with node weights and to 97.5\% with amplitude, both with an adjusted $p$ below 0.001. The threshold makes more false detections than the decoder in every benchmark group with node weights and in four of the six with amplitude, and on CapnoBase both threshold variants make false detections, 25 and 14, whereas the decoder makes none. In the neonates, however, the threshold applied to node weights is more accurate than WPPG, with 92.3\% against 91.1\% and an adjusted $p$ below 0.001.

\subsection{Execution time}\label{subsec:res-time}

With all detectors run in Python 3.14 on a MacBook Pro with an Apple M3 Max chip, one detector at a time, WPPG is the fastest detector on BIDMC and on the MIMIC PERform Testing and AF datasets: on MIMIC PERform Testing, it requires 0.0051\% of the signal duration, measured as in \citet{charlton2025msptdfast}, compared with 0.0244\% for MSPTDfast v2.

\section{Discussion}

WPPG makes the fewest false detections on every intensive care dataset but misses more beats than MSPTDfast, most clearly in neonates and in AF. The transition scores are a likely source of these misses: inter-beat intervals in AF vary widely, and an interval far from $\tau$ incurs a large log-squared penalty, so the decoder can prefer to drop a beat and restart at cost $R$. Transition scores that adapt to irregular rhythms could address this weakness, which matters for PPG-based AF screening \citep{ding2024af,ghasad2026afnet}.

Like the shortest path of \citet{aygun2020ibi}, WPPG selects PPG beats jointly as a sequence, but its transition scores follow the local pulse period rather than the average inter-beat interval, and its evidence is the VG centrality thresholded to detect ECG R-peaks \citep{koka2022vg,emrich2023vg}. The ablation shows that the decoder rather than the node weights reduces false detections: under the decoder, the normalised amplitude is about as accurate as the node weights, whereas a threshold introduces false detections on CapnoBase and, applied to node weights, increases them in every benchmark group.

FastWHVG, which thresholds the signal weighted by its node weights, likewise makes more false detections than WPPG on every intensive care dataset, although its 4-Hz high-pass filter may also contribute. In neonates, however, the threshold applied to node weights and FastWHVG are significantly more accurate than WPPG, which supports attributing these misses to the transition scores. VG node weights can thus serve as evidence for PPG pulses, as can the simpler normalised amplitude, but the precision of WPPG stems from the decoder rather than from the graph.

This study has limitations. The wearable recordings are analysed only at rest and only by agreement, so the accuracy under motion artefacts remains to be tested. WPPG works offline, so a causal version and its latency remain to be evaluated. Onsets, assessed only indirectly because no dataset annotates them, agree less with the other detectors than those of MSPTDfast.

\section{Conclusion}

On every intensive care dataset, WPPG makes fewer false detections than four open-source detectors, and none on the manually annotated recordings outside artefacts, but misses more beats than MSPTDfast, most clearly in neonates and AF. Its precision stems from the decoder rather than from the graph; AF screening, however, will require transition scores that adapt to irregular rhythms.

\section*{Statements and Declarations}

\paragraph{Funding}
No funding was received for conducting this study.

\paragraph{Competing interests}
The author has no competing interests to declare that are relevant to the content of this article.

\paragraph{Ethics approval}
This study analysed only publicly available, de-identified datasets and therefore did not require ethics approval.

\paragraph{Consent to participate}
Not applicable, because only publicly available, de-identified data were analysed.

\paragraph{Consent to publish}
Not applicable, because the article contains no identifiable individual data.

\paragraph{Data availability}
All datasets analysed in this study are publicly available: BIDMC \citep{pimentel2017bidmc,goldberger2000physionet}, \url{https://doi.org/10.13026/C2208R}; the MIMIC PERform datasets \citep{charlton2022benchmark,johnson2016mimic}, \url{https://doi.org/10.5281/zenodo.6807402}, with the AF labels of \citet{bashar2019noise,bashar2020afannot}; CapnoBase \citep{karlen2013capnobase}, \url{https://doi.org/10.5683/SP2/NLB8IT}; WESAD \citep{schmidt2018wesad}, \url{https://doi.org/10.24432/C57K5T}; PPG-DaLiA \citep{reiss2019dalia}, \url{https://doi.org/10.24432/C53890}; and W3-PPG \citep{w3ppg}.

\paragraph{Code availability}
The code of WPPG and of the evaluation is available from the corresponding author on reasonable request.

\paragraph{Authors' contributions}
Seungwoo Han is the sole author and was responsible for conceptualization, methodology, software, validation, formal analysis, investigation, data curation, visualization, project administration, writing -- original draft and writing -- review \& editing.

\bibliographystyle{unsrtnat}
\bibliography{manuscript}

\begin{thebibliography}{46}
\providecommand{\natexlab}[1]{#1}
\providecommand{\url}[1]{\texttt{#1}}
\expandafter\ifx\csname urlstyle\endcsname\relax
  \providecommand{\doi}[1]{doi: #1}\else
  \providecommand{\doi}{doi: \begingroup \urlstyle{rm}\Url}\fi

\bibitem[Tamura(2019)]{tamura2019bmel}
Toshiyo Tamura.
\newblock Current progress of photoplethysmography and {SPO2} for health
  monitoring.
\newblock \emph{Biomedical Engineering Letters}, 9\penalty0 (1):\penalty0
  21--36, 2019.
\newblock \doi{10.1007/s13534-019-00097-w}.

\bibitem[Charlton et~al.(2022{\natexlab{a}})Charlton, Kyriacou, Mant, Marozas,
  Chowienczyk, and Alastruey]{charlton2022procieee}
Peter~H. Charlton, Panicos~A. Kyriacou, Jonathan Mant, Vaidotas Marozas, Phil
  Chowienczyk, and Jordi Alastruey.
\newblock Wearable photoplethysmography for cardiovascular monitoring.
\newblock \emph{Proceedings of the IEEE}, 110\penalty0 (3):\penalty0 355--381,
  2022{\natexlab{a}}.
\newblock \doi{10.1109/jproc.2022.3149785}.

\bibitem[Charlton et~al.(2023)Charlton, Allen, Bail{\'o}n, Baker, Behar, Chen,
  Clifford, Clifton, Davies, Ding, Ding, Dunn, Elgendi, Ferdoushi, Franklin,
  Gil, Hassan, Hernesniemi, Hu, Ji, Khan, Kontaxis, Korhonen, Kyriacou, Laguna,
  L{\'a}zaro, Lee, Levy, Li, Liu, Liu, Lu, Mandic, Marozas,
  Mej{\'\i}a-Mej{\'\i}a, Mukkamala, Nitzan, Pereira, Poon, Ramella-Roman,
  Saarinen, Shandhi, Shin, Stansby, Tamura, Vehkaoja, Wang, Zhang, Zhao, Zheng,
  and Zhu]{charlton2023roadmap}
Peter~H Charlton, John Allen, Raquel Bail{\'o}n, Stephanie Baker, Joachim~A
  Behar, Fei Chen, Gari~D Clifford, David~A Clifton, Harry~J Davies, Cheng
  Ding, Xiaorong Ding, Jessilyn Dunn, Mohamed Elgendi, Munia Ferdoushi, Daniel
  Franklin, Eduardo Gil, Md~Farhad Hassan, Jussi Hernesniemi, Xiao Hu, Nan Ji,
  Yasser Khan, Spyridon Kontaxis, Ilkka Korhonen, Panicos~A Kyriacou, Pablo
  Laguna, Jes{\'u}s L{\'a}zaro, Chungkeun Lee, Jeremy Levy, Yumin Li, Chengyu
  Liu, Jing Liu, Lei Lu, Danilo~P Mandic, Vaidotas Marozas, Elisa
  Mej{\'\i}a-Mej{\'\i}a, Ramakrishna Mukkamala, Meir Nitzan, Tania Pereira,
  Carmen C~Y Poon, Jessica~C Ramella-Roman, Harri Saarinen, Md~Mobashir~Hasan
  Shandhi, Hangsik Shin, Gerard Stansby, Toshiyo Tamura, Antti Vehkaoja,
  Will~Ke Wang, Yuan-Ting Zhang, Ni~Zhao, Dingchang Zheng, and Tingting Zhu.
\newblock The 2023 wearable photoplethysmography roadmap.
\newblock \emph{Physiological Measurement}, 44\penalty0 (11):\penalty0 111001,
  2023.
\newblock \doi{10.1088/1361-6579/acead2}.

\bibitem[Park et~al.(2022)Park, Seok, Kim, and Shin]{park2022review}
Junyung Park, Hyeon~Seok Seok, Sang-Su Kim, and Hangsik Shin.
\newblock Photoplethysmogram analysis and applications: an integrative review.
\newblock \emph{Frontiers in Physiology}, 12:\penalty0 808451, 2022.
\newblock \doi{10.3389/fphys.2021.808451}.

\bibitem[Kim and Baek(2023)]{kim2023wearable}
Kwang~Bok Kim and Hyun~Jae Baek.
\newblock Photoplethysmography in wearable devices: a comprehensive review of
  technological advances, current challenges, and future directions.
\newblock \emph{Electronics}, 12\penalty0 (13):\penalty0 2923, 2023.
\newblock \doi{10.3390/electronics12132923}.

\bibitem[Lapsa et~al.(2024)Lapsa, Janeliukstis, Metshein, and
  Selavo]{lapsa2024review}
Didzis Lapsa, Rims Janeliukstis, Margus Metshein, and Leo Selavo.
\newblock {PPG} and bioimpedance-based wearable applications in heart rate
  monitoring---a comprehensive review.
\newblock \emph{Applied Sciences}, 14\penalty0 (17):\penalty0 7451, 2024.
\newblock \doi{10.3390/app14177451}.

\bibitem[Mej{\'\i}a-Mej{\'\i}a et~al.(2022)Mej{\'\i}a-Mej{\'\i}a, Allen,
  Budidha, El-Hajj, Kyriacou, and Charlton]{mejia2022chapter}
Elisa Mej{\'\i}a-Mej{\'\i}a, John Allen, Karthik Budidha, Chadi El-Hajj,
  Panicos~A. Kyriacou, and Peter~H. Charlton.
\newblock Photoplethysmography signal processing and synthesis.
\newblock In Panicos~A. Kyriacou and John Allen, editors,
  \emph{Photoplethysmography: Technology, Signal Analysis and Applications},
  pages 69--146. Academic Press, Amsterdam, 2022.
\newblock \doi{10.1016/b978-0-12-823374-0.00015-3}.

\bibitem[Jan et~al.(2019)Jan, Chen, Fu, Lin, Tsai, and Lin]{jan2019prv}
Hao-Yu Jan, Mei-Fen Chen, Tieh-Cheng Fu, Wen-Chen Lin, Cheng-Lun Tsai, and
  Kang-Ping Lin.
\newblock Evaluation of coherence between {ECG} and {PPG} derived parameters on
  heart rate variability and respiration in healthy volunteers with/without
  controlled breathing.
\newblock \emph{Journal of Medical and Biological Engineering}, 39\penalty0
  (5):\penalty0 783--795, 2019.
\newblock \doi{10.1007/s40846-019-00468-9}.

\bibitem[Ding et~al.(2024)Ding, Xiao, Wang, Holdsworth, and Hu]{ding2024af}
Cheng Ding, Ran Xiao, Weijia Wang, Elizabeth Holdsworth, and Xiao Hu.
\newblock Photoplethysmography based atrial fibrillation detection: a
  continually growing field.
\newblock \emph{Physiological Measurement}, 45\penalty0 (4), 2024.
\newblock \doi{10.1088/1361-6579/ad37ee}.

\bibitem[Park et~al.(2023)Park, Lee, Park, Lee, and Kim]{park2023pat}
Seongryul Park, Seungjae Lee, Eunkyoung Park, Jongshill Lee, and In~Young Kim.
\newblock Quantitative analysis of pulse arrival time and {PPG} morphological
  features based cuffless blood pressure estimation: a comparative study
  between diabetic and non-diabetic groups.
\newblock \emph{Biomedical Engineering Letters}, 13\penalty0 (4):\penalty0
  625--636, 2023.
\newblock \doi{10.1007/s13534-023-00284-w}.

\bibitem[Charlton et~al.(2022{\natexlab{b}})Charlton, Kotzen,
  Mej{\'\i}a-Mej{\'\i}a, Aston, Budidha, Mant, Pettit, Behar, and
  Kyriacou]{charlton2022benchmark}
Peter~H Charlton, Kevin Kotzen, Elisa Mej{\'\i}a-Mej{\'\i}a, Philip~J Aston,
  Karthik Budidha, Jonathan Mant, Callum Pettit, Joachim~A Behar, and Panicos~A
  Kyriacou.
\newblock Detecting beats in the photoplethysmogram: benchmarking open-source
  algorithms.
\newblock \emph{Physiological Measurement}, 43\penalty0 (8):\penalty0 085007,
  2022{\natexlab{b}}.
\newblock \doi{10.1088/1361-6579/ac826d}.

\bibitem[Han et~al.(2022)Han, Bashar, L{\'a}zaro, Mohagheghian, Peitzsch,
  Nishita, Ding, Dickson, DiMezza, Scott, Whitcomb, Fitzgibbons, McManus, and
  Chon]{han2022wepd}
Dong Han, Syed~Khairul Bashar, Jes{\'u}s L{\'a}zaro, Fahimeh Mohagheghian,
  Andrew Peitzsch, Nishat Nishita, Eric Ding, Emily~L. Dickson, Danielle
  DiMezza, Jessica Scott, Cody Whitcomb, Timothy~P. Fitzgibbons, David~D.
  McManus, and Ki~H. Chon.
\newblock A real-time {PPG} peak detection method for accurate determination of
  heart rate during sinus rhythm and cardiac arrhythmia.
\newblock \emph{Biosensors}, 12\penalty0 (2):\penalty0 82, 2022.
\newblock \doi{10.3390/bios12020082}.

\bibitem[Bishop and Ercole(2018)]{bishop2018msptd}
Steven~M. Bishop and Ari Ercole.
\newblock Multi-scale peak and trough detection optimised for periodic and
  quasi-periodic neuroscience data.
\newblock In Thomas Heldt, editor, \emph{Intracranial Pressure and
  Neuromonitoring {XVI}}, volume 126 of \emph{Acta Neurochirurgica Supplement},
  pages 189--195. Springer, Cham, 2018.
\newblock \doi{10.1007/978-3-319-65798-1_39}.

\bibitem[Martinez et~al.(2022)Martinez, Sel, Mortazavi, and
  Jafari]{martinez2022springdtw}
Jonathan Martinez, Kaan Sel, Bobak~J. Mortazavi, and Roozbeh Jafari.
\newblock {Boosted-SpringDTW} for comprehensive feature extraction of {PPG}
  signals.
\newblock \emph{IEEE Open Journal of Engineering in Medicine and Biology},
  3:\penalty0 78--85, 2022.
\newblock \doi{10.1109/ojemb.2022.3174806}.

\bibitem[Pettit et~al.(2024)Pettit, Charlton, and Aston]{pettit2024spar}
Callum Pettit, Peter~H. Charlton, and Philip~J. Aston.
\newblock Photoplethysmogram beat detection using symmetric projection
  attractor reconstruction.
\newblock \emph{Frontiers in Physiology}, 15:\penalty0 1228439, 2024.
\newblock \doi{10.3389/fphys.2024.1228439}.

\bibitem[Desai and Shi(2026)]{desai2026morphssf}
Scott Desai and Wei Shi.
\newblock {MorphSSF}: a fast slope-sum adaptive-period dilation algorithm for
  photoplethysmography beat detection.
\newblock \emph{Physiological Measurement}, 47\penalty0 (11), 2026.
\newblock \doi{10.1088/1361-6579/aec110}.

\bibitem[Scholkmann et~al.(2012)Scholkmann, Boss, and Wolf]{scholkmann2012ampd}
Felix Scholkmann, Jens Boss, and Martin Wolf.
\newblock An efficient algorithm for automatic peak detection in noisy periodic
  and quasi-periodic signals.
\newblock \emph{Algorithms}, 5\penalty0 (4):\penalty0 588--603, 2012.
\newblock \doi{10.3390/a5040588}.

\bibitem[Tuyen et~al.(2022)Tuyen, Vuong, and Ninh]{tuyen2022}
Luc~Tri Tuyen, Pham~Quoc Vuong, and Thach~Thi Ninh.
\newblock An optimized algorithm for peak detection in noisy periodic and
  quasi-periodic signals.
\newblock \emph{Bulletin of Electrical Engineering and Informatics},
  11\penalty0 (4):\penalty0 2025--2032, 2022.
\newblock \doi{10.11591/eei.v11i4.3655}.

\bibitem[Kazemi et~al.(2022)Kazemi, Laitala, Azimi, Liljeberg, and
  Rahmani]{kazemi2022}
Kianoosh Kazemi, Juho Laitala, Iman Azimi, Pasi Liljeberg, and Amir~M. Rahmani.
\newblock Robust {PPG} peak detection using dilated convolutional neural
  networks.
\newblock \emph{Sensors}, 22\penalty0 (16):\penalty0 6054, 2022.
\newblock \doi{10.3390/s22166054}.

\bibitem[Charlton et~al.(2025)Charlton, Arg{\"u}ello-Prada, Mant, and
  Kyriacou]{charlton2025msptdfast}
Peter~H Charlton, Erick~Javier Arg{\"u}ello-Prada, Jonathan Mant, and Panicos~A
  Kyriacou.
\newblock The {MSPTDfast} photoplethysmography beat detection algorithm:
  design, benchmarking, and open-source distribution.
\newblock \emph{Physiological Measurement}, 46\penalty0 (3):\penalty0 035002,
  2025.
\newblock \doi{10.1088/1361-6579/adb89e}.

\bibitem[Lacasa et~al.(2008)Lacasa, Luque, Ballesteros, Luque, and
  Nu{\~n}o]{lacasa2008vg}
Lucas Lacasa, Bartolo Luque, Fernando Ballesteros, Jordi Luque, and Juan~Carlos
  Nu{\~n}o.
\newblock From time series to complex networks: the visibility graph.
\newblock \emph{Proceedings of the National Academy of Sciences}, 105\penalty0
  (13):\penalty0 4972--4975, 2008.
\newblock \doi{10.1073/pnas.0709247105}.

\bibitem[Luque et~al.(2009)Luque, Lacasa, Ballesteros, and Luque]{luque2009hvg}
B.~Luque, L.~Lacasa, F.~Ballesteros, and J.~Luque.
\newblock Horizontal visibility graphs: exact results for random time series.
\newblock \emph{Physical Review E}, 80\penalty0 (4):\penalty0 046103, 2009.
\newblock \doi{10.1103/physreve.80.046103}.

\bibitem[Koka and Muma(2022)]{koka2022vg}
Taulant Koka and Michael Muma.
\newblock Fast and sample accurate {R}-peak detection for noisy {ECG} using
  visibility graphs.
\newblock In \emph{44th Annual International Conference of the IEEE Engineering
  in Medicine \& Biology Society (EMBC)}, pages 121--126, 2022.
\newblock \doi{10.1109/embc48229.2022.9871266}.

\bibitem[Emrich et~al.(2023)Emrich, Koka, Wirth, and Muma]{emrich2023vg}
Jonas Emrich, Taulant Koka, Sebastian Wirth, and Michael Muma.
\newblock Accelerated sample-accurate {R}-peak detectors based on visibility
  graphs.
\newblock In \emph{31st European Signal Processing Conference (EUSIPCO)}, pages
  1090--1094, 2023.
\newblock \doi{10.23919/eusipco58844.2023.10290007}.

\bibitem[Forney(1973)]{forney1973}
G.D. Forney.
\newblock The {Viterbi} algorithm.
\newblock \emph{Proceedings of the IEEE}, 61\penalty0 (3):\penalty0 268--278,
  1973.
\newblock \doi{10.1109/proc.1973.9030}.

\bibitem[Ellis(2007)]{ellis2007beat}
Daniel P.~W. Ellis.
\newblock Beat tracking by dynamic programming.
\newblock \emph{Journal of New Music Research}, 36\penalty0 (1):\penalty0
  51--60, 2007.
\newblock \doi{10.1080/09298210701653344}.

\bibitem[Pimentel et~al.(2015)Pimentel, Santos, Springer, and
  Clifford]{pimentel2015hsmm}
Marco A~F Pimentel, Mauro~D Santos, David~B Springer, and Gari~D Clifford.
\newblock Heart beat detection in multimodal physiological data using a hidden
  semi-{Markov} model and signal quality indices.
\newblock \emph{Physiological Measurement}, 36\penalty0 (8):\penalty0
  1717--1727, 2015.
\newblock \doi{10.1088/0967-3334/36/8/1717}.

\bibitem[Altuve and Monroy(2021)]{altuve2021hmm}
Miguel Altuve and Nelson~F. Monroy.
\newblock Hidden {Markov} model-based heartbeat detector using
  electrocardiogram and arterial pressure signals.
\newblock \emph{Biomedical Engineering Letters}, 11\penalty0 (3):\penalty0
  249--261, 2021.
\newblock \doi{10.1007/s13534-021-00192-x}.

\bibitem[Gao et~al.(2018)Gao, Teng, and Ertin]{gao2018edhmm}
Ju~Gao, Diyan Teng, and Emre Ertin.
\newblock A probabilistic approach for heart rate variability analysis using
  explicit duration hidden {Markov} models.
\newblock In \emph{IEEE Statistical Signal Processing Workshop (SSP)}, pages
  273--277, 2018.
\newblock \doi{10.1109/SSP.2018.8450781}.

\bibitem[Aygun et~al.(2020)Aygun, Ghasemzadeh, and Jafari]{aygun2020ibi}
Ayca Aygun, Hassan Ghasemzadeh, and Roozbeh Jafari.
\newblock Robust interbeat interval and heart rate variability estimation
  method from various morphological features using wearable sensors.
\newblock \emph{IEEE Journal of Biomedical and Health Informatics}, 24\penalty0
  (8):\penalty0 2238--2250, 2020.
\newblock \doi{10.1109/jbhi.2019.2962627}.

\bibitem[Schmidt et~al.(2018)Schmidt, Reiss, Duerichen, Marberger, and
  Van~Laerhoven]{schmidt2018wesad}
Philip Schmidt, Attila Reiss, Robert Duerichen, Claus Marberger, and Kristof
  Van~Laerhoven.
\newblock Introducing {WESAD}, a multimodal dataset for wearable stress and
  affect detection.
\newblock In \emph{Proceedings of the 20th ACM International Conference on
  Multimodal Interaction}, pages 400--408, 2018.
\newblock \doi{10.1145/3242969.3242985}.

\bibitem[Reiss et~al.(2019)Reiss, Indlekofer, Schmidt, and
  Van~Laerhoven]{reiss2019dalia}
Attila Reiss, Ina Indlekofer, Philip Schmidt, and Kristof Van~Laerhoven.
\newblock Deep {PPG}: large-scale heart rate estimation with convolutional
  neural networks.
\newblock \emph{Sensors}, 19\penalty0 (14):\penalty0 3079, 2019.
\newblock \doi{10.3390/s19143079}.

\bibitem[Charlton et~al.(2024)Charlton, Mant, and Kyriacou]{charlton2024cinc}
Peter~H. Charlton, Jonathan Mant, and Panicos~A. Kyriacou.
\newblock {MSPTDfast}: an efficient photoplethysmography beat detection
  algorithm.
\newblock In \emph{Computing in Cardiology}, volume~51, 2024.
\newblock \doi{10.22489/cinc.2024.045}.

\bibitem[Pimentel et~al.(2017)Pimentel, Johnson, Charlton, Birrenkott,
  Watkinson, Tarassenko, and Clifton]{pimentel2017bidmc}
Marco A.~F. Pimentel, Alistair E.~W. Johnson, Peter~H. Charlton, Drew
  Birrenkott, Peter~J. Watkinson, Lionel Tarassenko, and David~A. Clifton.
\newblock Toward a robust estimation of respiratory rate from pulse oximeters.
\newblock \emph{IEEE Transactions on Biomedical Engineering}, 64\penalty0
  (8):\penalty0 1914--1923, 2017.
\newblock \doi{10.1109/tbme.2016.2613124}.

\bibitem[Goldberger et~al.(2000)Goldberger, Amaral, Glass, Hausdorff, Ivanov,
  Mark, Mietus, Moody, Peng, and Stanley]{goldberger2000physionet}
Ary~L. Goldberger, Luis A.~N. Amaral, Leon Glass, Jeffrey~M. Hausdorff,
  Plamen~Ch. Ivanov, Roger~G. Mark, Joseph~E. Mietus, George~B. Moody,
  Chung-Kang Peng, and H.~Eugene Stanley.
\newblock {PhysioBank}, {PhysioToolkit}, and {PhysioNet}: components of a new
  research resource for complex physiologic signals.
\newblock \emph{Circulation}, 101\penalty0 (23):\penalty0 e215--e220, 2000.
\newblock \doi{10.1161/01.cir.101.23.e215}.

\bibitem[Johnson et~al.(2016)Johnson, Pollard, Shen, Lehman, Feng, Ghassemi,
  Moody, Szolovits, Celi, and Mark]{johnson2016mimic}
Alistair~E.W. Johnson, Tom~J. Pollard, Lu~Shen, Li-wei~H. Lehman, Mengling
  Feng, Mohammad Ghassemi, Benjamin Moody, Peter Szolovits, Leo~Anthony Celi,
  and Roger~G. Mark.
\newblock {MIMIC-III}, a freely accessible critical care database.
\newblock \emph{Scientific Data}, 3\penalty0 (1):\penalty0 160035, 2016.
\newblock \doi{10.1038/sdata.2016.35}.

\bibitem[Bashar et~al.(2019)Bashar, Ding, Walkey, McManus, and
  Chon]{bashar2019noise}
Syed~Khairul Bashar, Eric Ding, Allan~J. Walkey, David~D. McManus, and Ki~H.
  Chon.
\newblock Noise detection in electrocardiogram signals for intensive care unit
  patients.
\newblock \emph{IEEE Access}, 7:\penalty0 88357--88368, 2019.
\newblock \doi{10.1109/ACCESS.2019.2926199}.

\bibitem[Bashar(2020)]{bashar2020afannot}
Syed~Khairul Bashar.
\newblock Atrial fibrillation annotations of electrocardiogram from {MIMIC III}
  matched subset.
\newblock figshare, 2020.
\newblock URL \url{https://doi.org/10.6084/m9.figshare.12149091.v1}.

\bibitem[Karlen et~al.(2013)Karlen, Raman, Ansermino, and
  Dumont]{karlen2013capnobase}
Walter Karlen, S.~Raman, J.~M. Ansermino, and G.~A. Dumont.
\newblock Multiparameter respiratory rate estimation from the
  photoplethysmogram.
\newblock \emph{IEEE Transactions on Biomedical Engineering}, 60\penalty0
  (7):\penalty0 1946--1953, 2013.
\newblock \doi{10.1109/tbme.2013.2246160}.

\bibitem[Escobar~Londo{\~n}o et~al.(2026)Escobar~Londo{\~n}o,
  Barrientos~Garcia, Rechichi, Amprimo, Olmo, and Borz{\`\i}]{w3ppg}
Sof{\'\i}a Escobar~Londo{\~n}o, Danna~Valentina Barrientos~Garcia, Irene
  Rechichi, Gianluca Amprimo, Gabriella Olmo, and Luigi Borz{\`\i}.
\newblock {W3-PPG}: a synchronized multimodal dataset of {PPG} and inertial
  signals from multiple wearable devices.
\newblock Zenodo, version 1.0.0, 2026.
\newblock URL \url{https://doi.org/10.5281/zenodo.24496086}.

\bibitem[Peralta et~al.(2019)Peralta, Lazaro, Bailon, Marozas, and
  Gil]{peralta2019}
Elena Peralta, Jesus Lazaro, Raquel Bailon, Vaidotas Marozas, and Eduardo Gil.
\newblock Optimal fiducial points for pulse rate variability analysis from
  forehead and finger photoplethysmographic signals.
\newblock \emph{Physiological Measurement}, 40\penalty0 (2):\penalty0 025007,
  2019.
\newblock \doi{10.1088/1361-6579/ab009b}.

\bibitem[Behar et~al.(2014)Behar, Johnson, Clifford, and Oster]{behar2014jqrs}
Joachim Behar, Alistair Johnson, Gari~D. Clifford, and Julien Oster.
\newblock A comparison of single channel fetal {ECG} extraction methods.
\newblock \emph{Annals of Biomedical Engineering}, 42\penalty0 (6):\penalty0
  1340--1353, 2014.
\newblock \doi{10.1007/s10439-014-0993-9}.

\bibitem[Johnson et~al.(2014)Johnson, Behar, Andreotti, Clifford, and
  Oster]{johnson2014}
Alistair E.~W. Johnson, Joachim Behar, Fernando Andreotti, Gari~D. Clifford,
  and Julien Oster.
\newblock {R}-peak estimation using multimodal lead switching.
\newblock In \emph{Computing in Cardiology}, volume~41, pages 281--284, 2014.
\newblock URL \url{https://ieeexplore.ieee.org/document/7043034}.

\bibitem[Moeyersons et~al.(2019)Moeyersons, Amoni, Van~Huffel, Willems, and
  Varon]{moeyersons2019rdeco}
Jonathan Moeyersons, Matthew Amoni, Sabine Van~Huffel, Rik Willems, and
  Carolina Varon.
\newblock {R-DECO}: an open-source {Matlab} based graphical user interface for
  the detection and correction of {R}-peaks.
\newblock \emph{PeerJ Computer Science}, 5:\penalty0 e226, 2019.
\newblock \doi{10.7717/peerj-cs.226}.

\bibitem[Holm(1979)]{holm1979}
Sture Holm.
\newblock A simple sequentially rejective multiple test procedure.
\newblock \emph{Scandinavian Journal of Statistics}, 6\penalty0 (2):\penalty0
  65--70, 1979.
\newblock URL \url{https://www.jstor.org/stable/4615733}.

\bibitem[Ghasad et~al.(2026)Ghasad, Tiwari, Kamble, and
  Kamble]{ghasad2026afnet}
Preeti~P. Ghasad, Bhupendra Tiwari, Vipin Kamble, and Prathamesh Kamble.
\newblock {PPG-AFNet}: a lightweight and intelligible network for atrial
  fibrillation identification using photoplethysmography signals.
\newblock \emph{Biomedical Engineering Letters}, 16\penalty0 (4):\penalty0
  957--968, 2026.
\newblock \doi{10.1007/s13534-026-00556-1}.

\end{thebibliography}

\end{document}